\documentclass[conference]{IEEEtran}
\usepackage[T1]{fontenc}
\usepackage[utf8]{inputenc}
\usepackage{cite}
\usepackage{amsmath,amssymb,amsfonts}
\usepackage{graphicx}
\usepackage{textcomp}
\usepackage{xcolor}
\usepackage{xspace}
\usepackage{multirow}
\usepackage{booktabs}
\usepackage{array}
\usepackage{tabularx}
\usepackage[hyphens]{url}
\usepackage[hidelinks]{hyperref}
\ifdefined\XeTeXversion
\catcode"2019=\active
\def’{'}
\catcode"2018=\active
\def‘{`}
\catcode"201C=\active
\def“{``}
\catcode"201D=\active
\def”{''}
\catcode"2013=\active
\def–{--}
\catcode"2014=\active
\def—{---}
\fi

\def\system{TranslActive\xspace}

\newcommand{\Description}[1]{}

\usepackage{eso-pic}
\AddToShipoutPictureBG*{\AtPageLowerLeft{\raisebox{0.42in}{\makebox[\paperwidth][c]{\parbox{7in}{\centering\scriptsize
\copyright~2027 IEEE. Personal use of this material is permitted. Permission from IEEE must be obtained for all other uses, in any current or future media, including reprinting/republishing this material for advertising or promotional purposes, creating new collective works, for resale or redistribution to servers or lists, or reuse of any copyrighted component of this work in other works.}}}}}
\begin{document}
\title{TranslActive: Supporting Translators' Active Intervention in Machine Translation with LLMs}
\author{
\IEEEauthorblockN{Junhyeong Hwangbo\textsuperscript{1},
Soohyun Lee\textsuperscript{1},
Hyeon Jeon\textsuperscript{2}, and
Jinwook Seo\textsuperscript{1,*}}
\IEEEauthorblockA{\textsuperscript{1}Seoul National University, Seoul, South Korea\\
hwangbo@hcil.snu.ac.kr, shlee@hcil.snu.ac.kr, jseo@snu.ac.kr}
\IEEEauthorblockA{\textsuperscript{2}Aarhus University, Aarhus, Denmark\\
hj@cs.au.dk}
\IEEEauthorblockA{\textsuperscript{*}Corresponding author}
}
\maketitle

\begin{abstract}
Machine translation is commonly integrated into translators’ work through post-editing, which limits them to passively editing machine output.
This workflow reduces their control over the translation process, relegating them to less creative and more mechanical tasks.
We aim to facilitate their autonomy and expertise throughout the machine translation process by aligning LLMs with their cognitive processes and professional workflows.
Through iterative design with translation professors, we introduce TranslActive, an interactive machine translation system that empowers translators to actively intervene and control throughout the machine translation process.
In a user study with 12 translators (2+ years of experience), we found that TranslActive captures their intentions and enhances their sense of agency and control.
\end{abstract}


\section{Introduction}

Machine translation restricts translators’ role to passive editing.
A common practice is Machine Translation Post-Editing (MTPE), a translation workflow that uses pre-translated text generated by machine translation as a basis, then human translators refine it to produce the final translation~\cite{nitzke-2024-decisions}.
Despite its adoption due to advantages in repetitive content~\cite{guerberofarenas-2008-productivity, perez-2024-rethinking, cholewska-2021-machine}, the current MTPE paradigm is generally perceived unfavorably by translators~\cite{dorst-2023-professional, guerberofarenas-2013-professional}.
Under this workflow, translators lose control and autonomy throughout the translation process, unable to fully utilize their expertise and confined to repetitive and passive editing activities~\cite{jimenezcrespo-2025-ai, moorkens-2017-assessing}.
Translators use generative AI selectively for translation-related support but remain reluctant to rely on it for core translation tasks~\cite{jimenezcrespo-2025-ai, rivasginel-2025-translators}.

The goal of our project is to empower translators to actively intervene throughout the machine translation process, leveraging their expertise while maintaining their autonomy.
This work explores a long-standing question in HCI research on machine translation: ``Where should we insert the human in the machine translation loop?''~\cite{green-2015-natural, carpuat-2025-interdisciplinary}.
The conventional MTPE paradigm places humans at the end of the process and treats machine translation as a black box.
The recent development of Large Language Models (LLMs) has opened up new opportunities through their remarkable proficiency in translation and their ability to understand complex user instructions and intentions~\cite{karpinska-2023-large}.
However, current linear interfaces of LLMs, such as chat-based ones, are not suited for translation workflows~\cite{siu-2024-revolutionising, lee-2023-artificial}, and translators' adoption of translation technology remains limited due to system designs that do not consider their perspectives~\cite{fan-2023-application, jimenezcrespo-2024-exploring, jimenezcrespo-2025-ai}.
To build a system addressing both human-AI interaction~\cite{riche-2025-aiinstruments} and translation perspectives~\cite{green-2015-natural, benjamin-2000-translators, he-2024-exploring}, we identified key elements and built an initial prototype through our literature review of translation practices.
We then collaborated with translation professors to refine our approach for aligning LLMs to the cognitive processes of professional translation.

Through this work, we introduce \system, an interactive machine translation system that empowers translators to take active control of the machine translation process. 
Rather than limiting translators' role to post-editing, \system enables direct intervention with adjustments and refinements throughout the translation process.
\system abstracts and captures the translator's intentions and stylistic preferences, translating them into principles based on translation theory~\cite{chesterman-2016-memes}. 
For example, translators can establish translation principles across multiple dimensions, including syntactic (e.g., ``Use simple sentence structures''), semantic (e.g., ``Use figurative language frequently''), and cultural (e.g., ``Maintain humorous and casual mood'') aspects (\autoref{fig:interface}).
These principles can be easily created and modified to fit an individual translator's unique needs, giving them intuitive control over the guidance provided to the LLM.
Additionally, the system maintains context across chapters by summarizing key content and ensuring consistency in terminology through a glossary function.
The system automatically evaluates and manages these principles and functions across chapters using LLM-generated scores, while allowing translators to maintain manual control.

We conducted an exploratory user study with 12 translators to understand how they interact with LLMs and intervene in the translation process through \system.
Participants found this way of interacting with LLMs intuitive and reported that \system captured their high-level intentions as translation principles.
Participants also perceived TranslActive as well-suited for professional translation workflows, and most expressed interest in using such a system in their own work.
Based on findings and feedback from translators regarding this approach, we discuss design implications for interactive machine translation and broader possibilities for expert-AI collaboration.
Translation offers a particularly valuable lens for exploring this potential, as it is one of the foundational domains where AI and HCI have long intersected.

The primary contributions of this paper are:
\begin{enumerate}
    \item TranslActive, an interactive machine translation system that enables translators to actively intervene and apply high-level control throughout the machine translation process, designed through an iterative process with translation professors.
    
    \item A user study with 12 translators exploring how they experience interactive machine translation and its potential for their practice, leading to emergent insights about expert-AI collaboration.
\end{enumerate}

\section{Related Work}
\label{sec:related_work}

\subsection{Machine Translation and MTPE}
\label{subsec:MachineTranslation}

Over the past decade, represented by Google Translate~\cite{wu-2016-googles}, machine translation systems have dramatically improved translation quality and fluency.
Computer-assisted translation (CAT) tools, also known as translation environments, integrate various translation supports, such as machine translations.
Machine translation systems can be categorized into several approaches: interactive translation prediction~\cite{green-2014-predictive}, post-editing~\cite{herbig-2020-mmpe}, and adaptive machine translation~\cite{moslem-2023-adaptive}.
As they ultimately involve human refinement of machine-generated translations, they can be understood from a post-editing perspective~\cite{brivaiglesias-2023-impact}.

While MTPE has become dominant in certain translation domains with simple or repetitive content due to productivity gains~\cite{gaspari-2015-survey}, its limitations are pronounced in expert translation domains such as literary works, leading to minimal adoption~\cite{hansen-2022-humanadapted}.
Translators report decreased job satisfaction when primarily engaged in post-editing tasks, describing them as less creative, more edit-intensive, and more mechanical than traditional translation work~\cite{guerberofarenas-2013-professional, moorkens-2017-assessing}.
Translation is a creative and professional process that combines extensive linguistic knowledge, domain expertise, and cultural insights~\cite{benjamin-2000-translators, chesterman-2016-memes}.
However, current approaches fail to adequately utilize these capabilities, are difficult to trust, and cause translators to lose control and autonomy~\cite{jimenezcrespo-2025-ai}.

Machine translation represents an early intersection between HCI and AI research~\cite{green-2015-natural}.
Translation environments have received significant attention, with research exploring intelligibility~\cite{coppers-2018-intellingo} and enhanced editing experience~\cite{lee-2021-intellicat}.
However, because machine translation systems typically operate as black boxes with limited interpretability, these approaches have primarily focused on improving post-editing workflows.
In our work, we propose a novel approach to machine translation that involves translators leveraging their professional expertise to actively intervene throughout the entire machine translation process.

\subsection{Translators with Translation Technologies}
\label{subsec:Automation}

Translators have undergone initial resistance and subsequent adoption of various translation technologies~\cite{vieira-2020-automation}.
The trend towards MTPE workflows with CAT has become dominant in certain sectors of the translation industry, and many translators have experience with MTPE even if they do not prefer it~\cite{jimenezcrespo-2025-ai}.
Each time new technologies advance, many translators fear potential job displacement or devaluation of their skills~\cite{pym-2021-automation, vieira-2020-automation}.
However, translation studies argue that the role of translators will evolve rather than be completely substituted~\cite{pym-2021-automation, siu-2024-revolutionising}.
They suggest that translators are increasingly taking on roles akin to project managers, overseeing the translation process, managing quality control, and making high-level decisions about translation strategies~\cite{pym-2021-automation}.

However, AI translation systems have not adequately met translators' demands.
Translation technology has historically been developed without substantial input from practitioners~\cite{jimenezcrespo-2025-ai, jimenezcrespo-2024-exploring}.
Moreover, non-AI experts often find it challenging to effectively integrate these advanced technologies into their workflows due to the absence of appropriate interfaces~\cite{zamfirescupereira-2023-johnny}.
Despite initial reservations, many translators have expressed interest in and need for leveraging AI tools like GPT in their work~\cite{siu-2024-revolutionising}.
There is a growing demand for translator-oriented systems that consider HCI and Human-Centered AI perspectives~\cite{jimenezcrespo-2024-exploring, jimenezcrespo-2025-ai}.

\subsection{Capabilities and Applications of LLMs in Creative Works}
\label{subsec:LLMCapability}

In the realm of translation, LLMs have demonstrated remarkable proficiency, surpassing traditional neural machine translation systems~\cite{karpinska-2023-large}.
Researchers are now exploring ways to incorporate translation-specific techniques into LLMs, such as integrating translation technology from CAT functionality~\cite{mu-2023-augmenting} and implementing human-like strategies~\cite{he-2024-exploring}.
Recent studies have begun to explore the potential of LLMs in tackling the challenges of literary translation~\cite{karpinska-2023-large, wu-2024-perhaps}.

There has been an explosion of recent work that demonstrates how LLMs can be integrated into creative processes~\cite{yuan-2022-wordcraft, reza-2024-abscribe, suh-2024-luminate}.
Studies have explored various systems for effectively leveraging LLMs to augment human capabilities~\cite{petridis-2024-constitutionmaker}, and how humans interact with LLMs by their intents~\cite{gmeiner-2025-intent}.
Several studies focused on professional work in creative fields, mainly writing~\cite{tang-2025-understanding}.
However, research on how translators interact with and utilize LLM-based systems remains limited, presenting a gap in their practical implications in translation.
We propose \system, a system that enables translators to maintain agency and control while leveraging LLM capabilities throughout the translation process.
\section{Design Goals and Process}

We describe the process of designing a novel interactive machine translation system, first introducing the design goals and then outlining the design process and its results.

\subsection{Design Goals}

We establish our design goals by considering machine translation research~\cite{green-2015-natural}, the integration of Human-AI Interaction~\cite{riche-2025-aiinstruments}, and translation workflows~\cite{jimenezcrespo-2025-ai}.
To enable active intervention throughout the translation process, our system must empower translators to directly shape machine translation outputs through iterative refinement.

\textbf{DG 1. Enable intuitive and transparent interaction with LLMs for translators:}
The system should lower the barrier to instructing LLMs and expose the basis of each translation.
This addresses translators’ distrust of LLMs and their difficulty using them.

\textbf{DG 2. Enable translators to maintain autonomy and control throughout the entire translation process:} 
This goal addresses autonomy, control, and agency, which are identified as major problems in existing machine translation processes and considered core elements for human-centered AI system design.
To achieve DG 2, we establish the following three sub-goals.

\textbf{DG 2-1. Extract translators' intentions: }
The system should capture high-level translation strategies and preferences from translators’ work.
These must be grounded in established translation practice and presented without adding cognitive load.

\textbf{DG 2-2. Support verification and modification of LLM's understanding of translator intentions: }
Translators should be able to inspect, refine, and override the system’s interpretation of their intentions, so that final outputs reflect their professional judgment and stylistic preferences.

\textbf{DG 2-3. Leverage translators' professional expertise: }
The system should align with translators’ cognitive models. Translators should apply professional knowledge throughout the process rather than post-edit black-box output.

\textbf{DG 3. Adapt to dynamically changing contexts in translation:} 
Context, style, and strategy shift across chapters, text types, and audiences.
The system should adapt to these shifts and learn from translators’ evolving decisions, while working within LLM context-window limits.

\textbf{DG 4. Have a familiar interface with existing CAT tools:}
The system interface should align with established CAT tool conventions to minimize the learning curve and ensure seamless integration into existing translation workflows.

\subsection{Design Process}
\subsubsection{Building initial prototype}

\label{sec:initial}

Aligned with our established Design Goals, we designed the system from translators' workflow perspective by understanding the cognitive processes involved. 
To do so, we reviewed a wide range of translation literature, including translator guidebooks, educational materials, and research papers from translation theory.
However, despite our extensive investigation, we could not find a general model that explains translators' cognitive processes.
This problem led us to shift our approach: we developed an initial prototype and sought feedback from translation experts to refine and validate it.  
To do this, we identified key elements commonly used in translation through a literature review and developed a prototype system that manages these elements as rules that change with context.

\subsubsection{Feedback by Experts}
\label{sec:feedback}

Because our research bridges AI and HCI with translation, we wanted our experts to be familiar not only with translation but also with AI technology, typically LLMs, and to have publications about translators' use of AI technology. 
We recruited four professors in the field of translation.
They are actively conducting translation research, including AI-enabled translation, and actually teach translators at universities and graduate schools.
Each expert had at least 20 years of experience in their field.

We conducted a single in-person feedback session for each expert.
In each session, we showed our prototype and explained its functionality.
We then guided the experts in using our system while answering their questions about the design and inner logic.
We explained the foundations of translation studies used to design the system and conceptualize the workflow, and received validation and feedback on these aspects.
We also received feedback on the user study design for translators.
Each feedback session lasted about two hours on average, and we also received feedback on specific aspects through email correspondence.
We compensated experts with the equivalent of 30 USD per hour.

\subsubsection{Outcomes of Expert Feedback}
The expert sessions yielded the following outcomes, which were reflected in the final design of TranslActive.

\textit{Interface validation.}
All four experts found the two-panel layout intuitive and appropriate for translators, and they responded positively to the system's rule-based configuration.
We therefore retained the overall layout.

\textit{Grounding rules in translation theory.}
The initial prototype, which organized key elements into context, glossary, and rules based on translation literature and workflows, was positively received.
However, the rules, which were intended to model translators' thought processes that the literature did not specify, took the form of a flat list of directives.
One expert suggested Chesterman's classification of translation strategies~\cite{chesterman-2016-memes} to structure them.
The experts approved the revised categorization through follow-up correspondence, and one expert further reviewed its outputs on sample translations.

\textit{Exposing system internals and control.}
The experts suggested giving translators more direct visibility into, and control over, the system's internal logic.
In the initial prototype, scores were computed internally, and rules were displayed only as a simple, abstracted list.
In response, we displayed each intention element's score and full content in the panel, and enabled translators to edit scores and rule content and to easily switch elements between main and candidate status.

\textit{User study design.}
We also discussed the user study with the experts.
Following their advice that translation is a personalized, expert process, we focused on subjective experiences and qualitative findings rather than accuracy or completion time.
We describe this in detail in Section V.
\begin{figure}[t]
  \centering
  \includegraphics[width=\linewidth]{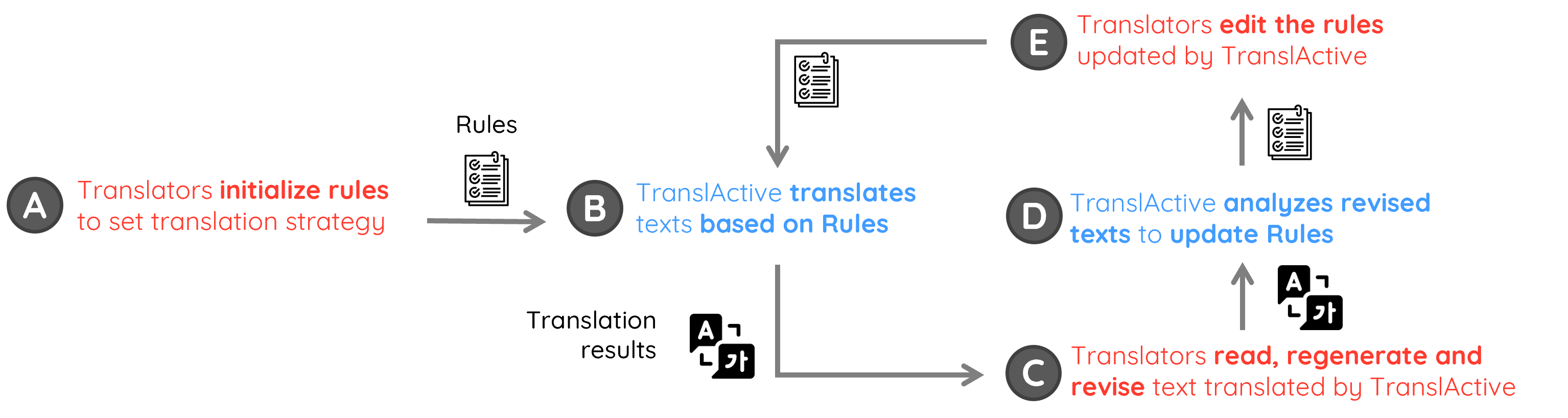}
  \caption{The \system loop: (A) initialize rules; (B) translate; (C) review, regenerate, and revise text; (D) analyze revisions to propose updated intention elements on request; (E) review and edit them before further translation.}
  \Description{Translators initialize translation rules, then review generated translations. They trigger analysis of revisions and can inspect the resulting intention elements before the next translation iteration.}
  \label{fig:workflow}
\end{figure}

\begin{figure*}[t]
  \centering
  \includegraphics[width=\linewidth]{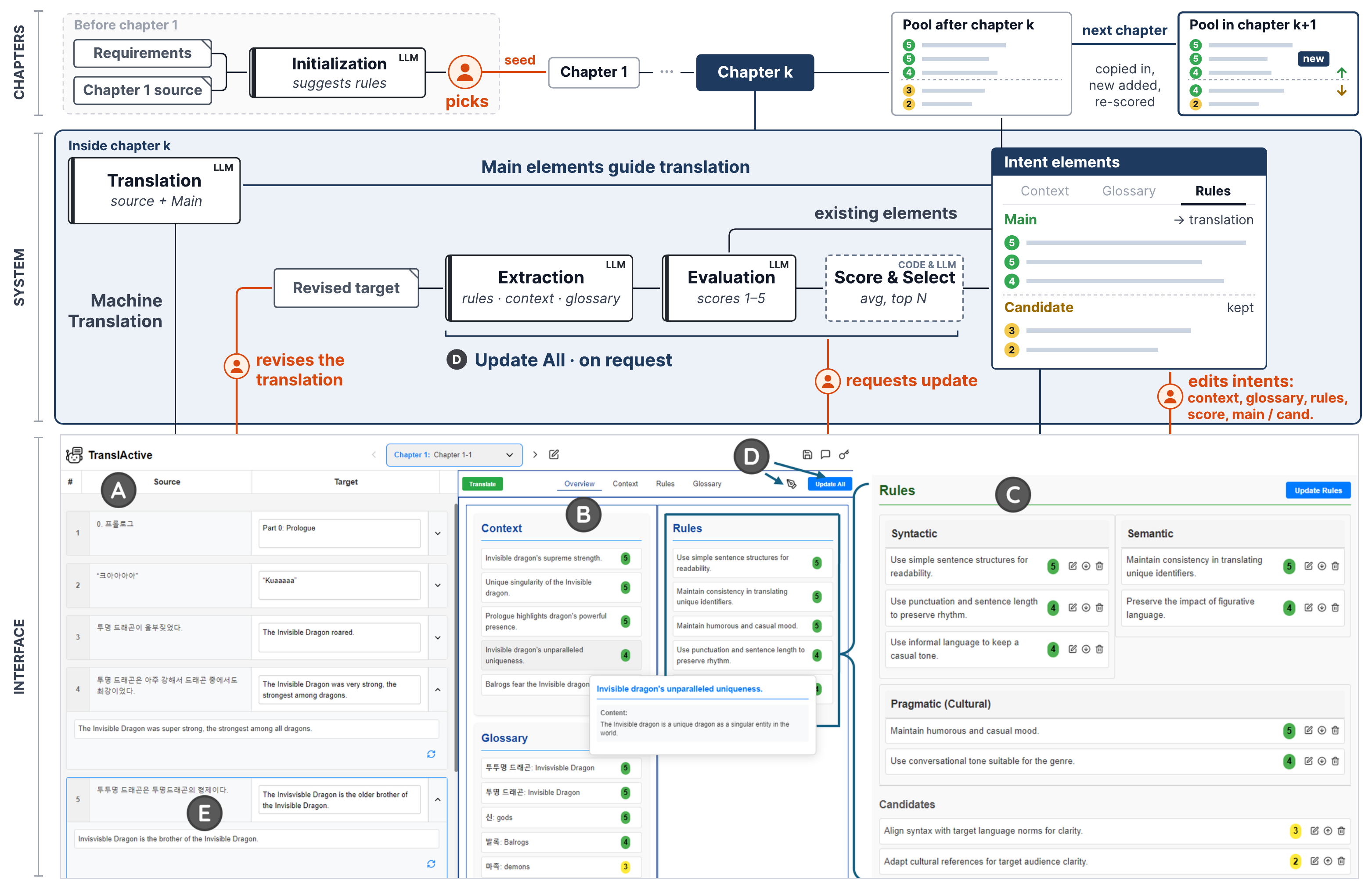}
  \caption{\system architecture and interface. The upper diagram shows translation, on-request extraction and evaluation, and selection of main and candidate intention elements across chapters. The interface below provides (A) the translation panel, (B) the intent overview, (C) detailed rules and retained candidates, (D) update and edit controls, and (E) sentence-level alternatives. The top row shows initialization and how intention elements carry forward to the next chapter.}
  \Description{The system diagram connects translation and revised text to extraction, evaluation, scoring, and selection of intention elements. It shows these elements carried across chapters above the original interface, with translation and intent panels; initialization appears at the start of the chapter sequence.}
  \label{fig:interface}
  \label{fig:initpanel}
\end{figure*}

\section{\system}

Through the iterative feedback sessions with experts, we designed \system, an interactive machine translation system in which translators steer an LLM through editable \emph{intention elements}.
Similar to existing CAT interfaces (DG4), \system consists of a translation panel on the left (\autoref{fig:interface}A) and an intent panel on the right (\autoref{fig:interface}B).
We implemented it with TypeScript, React, and the OpenAI API (GPT-4o).

\subsection{Workflow}
The workflow consists of an iterative interaction between translators and the system (\autoref{fig:workflow}).
We assume a source text consisting of multiple chapters of 20 to 30 sentences each.
Translators first initialize translation rules, exploring and selecting rules the system recommends by analyzing the first chapter (\autoref{fig:workflow}A).
The system then translates the chapter according to these rules (\autoref{fig:workflow}B), and translators review, regenerate, and revise the output (\autoref{fig:workflow}C).
When translators request an update, the system analyzes the source text together with the original and revised translations to propose intention elements that reflect their preferences (\autoref{fig:workflow}D).
Translators review, modify, or add to these elements (\autoref{fig:workflow}E), and the refined elements guide the translation of the next chapter, starting a new iteration.

\subsection{Intent Panel}
The intent panel manages three types of intention elements: context, glossary, and rules.
We identified these as central elements of the translation process through a literature review~\cite{lin-2015-effectiveness, guillou-2013-analysing, chesterman-2016-memes} and refined them in discussion with the experts.
Each element is scored so that the system can retain important elements from previous chapters while adapting to the current one (DG3).

\subsubsection{Context}
The context section contains background information, settings, and key themes of the source text, which are crucial for consistency in long texts~\cite{lin-2015-effectiveness}.
Because passing the entire text to an LLM can degrade its performance, \system summarizes key contextual elements concisely.
When a new chapter begins, the system summarizes and scores both important elements from previous chapters and content from the current chapter, preserving essential context within the LLM's limits.

\subsubsection{Glossary}
The glossary contains pairs of source terms and their translations, which are also crucial for consistency~\cite{guillou-2013-analysing}.
\system identifies key terms, concepts, and names in the source text and proposes contextually appropriate translations.
Whereas translation memories in CAT tools statically reuse a translator's previous word choices, \system lets translators directly add and edit pairs (DG2-2, DG3).

\subsubsection{Rules}
The rules section (\autoref{fig:interface}C) abstracts translators' strategies into three categories based on Chesterman's translation strategies~\cite{chesterman-2016-memes}: syntactic rules address language structure and form, semantic rules address meaning transfer, and pragmatic rules address the overall message and its effect on the target audience, including cultural aspects.
\system extracts rules by analyzing the source text, the machine translation, and the translator's revised target text.

\subsubsection{Initialization}
At the start of the first chapter, the panel contains no intention elements.
Translators enter their requirements, and the system recommends initial rules based on these requirements and the source text.
Translators select preferred rules, regenerate them with revised requirements if needed, and confirm the selection for the initial translation (\autoref{fig:interface}, top).

\subsubsection{Updating Intention Elements}
After translating a portion of the text, translators can request an update (DG2-1).
\system then extracts context, glossary, and rule elements from the source text, the machine translation, and the revised translation, and an LLM scores both new and existing elements from 1 to 5 for their appropriateness to the current chapter.
The score of an existing element is the average of its previous and new scores.
Elements with the top-$N$ scores become \emph{main} elements used in translation prompts, where $N$ is adjustable by users; the remaining \emph{candidate} elements are retained so they can be used again when a relevant context reappears.
In edit mode (\autoref{fig:interface}D), translators can edit or delete elements, change their scores, switch them between main and candidate, and add new ones with the same LLM-assisted ideation as in initialization (DG2-2).

\subsection{Translation Panel}
Translators trigger translation of the current chapter from the translation panel.
The system prompts the LLM with the source text and the main intention elements, formatted by type.
Translators can accept each suggested sentence, regenerate a different alternative (\autoref{fig:interface}E), or revise it directly to produce the final output.
\section{User Study}

We conducted an exploratory user study with 12 translators to address the following research questions, aligned with our design goals.

\begin{itemize}
    \item[\textbf{RQ1}] How does TranslActive support translators’ interaction with LLMs in translation?
    \item[\textbf{RQ2}] How does TranslActive support translators in actively intervening throughout the machine translation process?
    \item[\textbf{RQ3}] How do translators perceive an interactive machine translation system in their practical workflows?
\end{itemize}
Our study was approved by the institutional review board (IRB) from the local university.

\subsection{Study Rationale}
We designed our study in consultation with the four translation professors involved in our system design (Section III-B). Translation is a highly subjective and expertise-driven activity, and evaluating professional translation through brief, time-constrained tasks presents inherent limitations. Rather than designing a controlled experiment to demonstrate improvements in efficiency or quality, we deliberately excluded task completion time and objective translation quality from our evaluation metrics. We recognized that this decision would limit our ability to make strong comparative performance claims, but prioritized exploring translators’ subjective experiences and professional judgments of a novel intent-centered workflow. Our study therefore focused on understanding how translators experience interacting with LLMs through TranslActive, intervening throughout the translation process, and the potential of this workflow in their professional practice.

\subsection{Study Design}
\textit{Participants.} We recruited 12 participants through two online translator communities and snowball sampling. Participants had at least two years of professional translation experience or formal translation education lasting more than two years, including freelance and in-house translation experience and graduate-level training. They were aged 24–33 years (M = 29, SD = 2.55), and nine reported limited prior experience with LLMs.

\textit{Chat-based reference session.} We developed a GPT-4o-powered chat interface integrated alongside the translation panel to provide conventional conversational LLM assistance. Given participants’ limited experience with LLM-assisted translation, we intentionally placed this session before TranslActive to provide initial hands-on experience and a common reference for reflecting on the new workflow.

\textit{Tasks. }Participants translated approximately 200 words from Korean to English within 20 minutes, aiming for moderate translation quality. Following the professors’ feedback, we selected manageable texts so participants could experience the proposed workflow within the study session. Based on translation text-type classifications~\cite{reiss-1981-type}, we selected three text types: operational (a presidential cabinet-meeting speech), expressive (a fantasy web novel), and audio-medial (a children’s science comic). Four participants were assigned to each text type and translated two such texts, one per interface, each split into two chapters.

\textit{Procedure.} We conducted remote sessions through recorded Zoom calls. After providing informed consent, participants completed a demographic questionnaire covering their translation experience and prior use of MT and LLMs. They first completed a translation task using the chat-based interface, followed by a five-minute break. We then introduced TranslActive and guided participants through a second translation task. After both sessions, participants completed a short questionnaire about their experiences with each interface, which we used to prompt a semi-structured interview in which they explained the reasoning behind their responses. Each study session lasted up to 90 minutes.

\section{Results}
We organize our qualitative findings by research question.

\subsection{RQ1: Interaction with LLMs}

TranslActive helped participants move beyond simple, explicit instructions and convey higher-level intentions to the LLM. 
Participants already trusted LLM output to a considerable degree (8/12). Half attributed this to the natural-language interaction, which allowed them to judge outputs with their own linguistic expertise; as T9 put it, “in the end, we were just using natural human language.” With the chat-based interface, however, participants mostly gave simple, explicit instructions, and several noted that they translated more superficially, without considering context or target audience.

With TranslActive, by contrast, participants noted that its prompting assistance helped them convey what they wanted and made prompts easier to modify and reuse. T7 explained, “Even though I just spoke casually, it generated more specific rules compared to what I said.” T1, who had initially struggled with LLMs, found that TranslActive “helped me articulate my translation needs more clearly.” Some participants also became more interested in using LLMs in their own work; T7 said she would try using LLMs “in a similar way” until such a system becomes available.

These observations suggest that translators’ main barrier was not distrust of LLM output, as we had assumed in DG1, but articulating their intentions in a form the LLM could act on, which the intention elements helped address.

\subsection{RQ2: Active Intervention in the Translation Process}

TranslActive enabled participants to intervene before, during, and after translation rather than only post-editing its output.
Seven participants highlighted setting target audiences, cultural considerations, and terminology before translation. T11 contrasted this with her everyday use of ChatGPT: “I could set these things up in advance so I wouldn’t have to correct them one by one later.” T2 noted that tone and manner could be kept consistent across continuing passages “with just one click,” a task that translators otherwise resolve manually. Six participants also used the regenerate function as a natural part of their workflow.

Most participants (11/12) reported that the system’s structure for representing intentions aligned with how they think about translation. Participants described the division into context, glossary, and rules as intuitive; T2 noted that she “could modify it according to the desired context, rules, and glossary.” All participants readily understood the syntactic, semantic, and pragmatic categories of rules, and T1 valued being able to adjust each of these aspects as needed.

Participants also found that the system captured intentions they had not explicitly stated. Almost all participants (11/12) felt that TranslActive understood their intentions better than the chat-based interface. T4 observed that although her intentions “weren’t clearly organized,” the system still read them well as the translation progressed. During initialization, T7 found that it added rules “I needed but couldn’t recall at the moment,” and T5 described the principles extracted during the update between chapters as “really precise.” All 12 participants used the update function after the first chapter, and the extracted elements guided the translation of the second. For example, T4 wrote only a brief requirement at initialization, yet once the rules were updated from her revisions she “definitely felt it was better,” adding that “it catches my intention a bit better.” T9 added that this extraction reduced the effort of re-examining her own translation strategies.

The intention elements also shaped how participants revised the output. T9 found it difficult to know where to start revising with the chat-based interface, whereas with TranslActive the predefined settings let her approach the output as her own initial translation: “A standard was established internally, and I could move through the process more easily.”

\subsection{RQ3: Perceptions in Practical Workflows}

Participants found TranslActive easy to adopt and suited to professional practice, valuing its process as well as its output. T4 said that “after hearing the explanation once, I was able to use it comfortably,” and T5 contrasted the year it took her to learn her current CAT tool with the short time she expected to need for TranslActive. Although initialization took extra time, most participants (10/12) completed an initial draft, and four mentioned that the overall process felt faster.

Most participants judged TranslActive’s output to be better than that of the chat-based interface, and five participants specifically noted its ability to maintain contextual nuances across sentences. T12 was surprised that it “finds and inserts connections between the preceding and following sentences on its own.” T7 described her expectations of the chat-based interface as low, since it felt like “just transferring words,” and noticed improvements in TranslActive’s handling of repeated words and tone. Notably, T8, who found the output quality the same, still preferred the translation process.

Participants also identified challenges. Although they found the interface simple, several noted that mastering all of its features would require more time, and they contrasted these unfamiliar features with the chat interface, which they could use immediately. Participants also requested stronger support for the final stages of translation, such as more varied regeneration and post-editing features.

Finally, eight participants expressed a desire to use such a system in their work without being asked. T4 situated this in current MTPE practice, describing initial machine translations as output that “may look plausible” but is “often full of holes,” and suggested the workflow could improve this stage. T2 wanted to test it on specialized translation beyond the texts used in the study.
\section{Discussion}

\label{sec:discussion}

We present design implications for interactive machine translation, then discuss expert-in-the-loop collaboration with generative AI and the limitations of our work.

\subsection{Design Implications: Interactive Machine Translation}

\textit{Interdisciplinary Approaches. }
Designing interactive machine translation required interdisciplinary investigation.
While research existed in machine translation that bridged both fields, most studies leaned toward either translation or HCI~\cite{green-2015-natural, carpuat-2025-interdisciplinary}.
Our system, developed through the collaboration of translation professors, received positive evaluations from translators regarding its foundations in translation studies.
We hope this work stimulates more discussion at the intersection of these academic fields.

\textit{Translators as Ground Truth. }
\system, targeting professionals, treats translators' output as ground truth.
Our system assumes translators can consistently produce quality output.
While LLMs may generate biased or incorrect text, translators can control this through their strong textual capabilities.
This approach fundamentally differs from systems that prioritize AI-generated output, instead positioning human expertise as the standard against which machine translation should be evaluated and aligned.

\textit{Personalization. }
TranslActive personalizes output through systematic prompt engineering and principle setting, but personalization could extend across the translation process.
Fine-tuning models on translators’ own output before translation, and allowing finer-grained intervention during translation, such as choosing which principles apply to each sentence, would give translators ownership of both their data and the process.
Because such a model would belong to the translator rather than a company, it could ease concerns about source text leaking to commercial AI and about companies training models on translator data while cutting translator pay~\cite{carpuat-2025-interdisciplinary, chechelnitsky-2026-locating}.
After translation, the system could offer multiple regeneration alternatives and post-editing suggestions guided by the current intention elements, with features enhanced by participants' requests.

\subsection{Expert-in-the-loop with Gen AI}

Recent HCI discourse on creative professionals centers on two themes: fear of replacement and possibilities for collaboration.
As generative AI has rapidly improved, the first has moved from speculation to actual loss of work and income~\cite{soa-2024-survey}, and some professionals now refuse to allow their work to be used in AI training over copyright and job concerns~\cite{varanasi-2025-ai}.
Our approach, aligned with translation studies, takes up the second theme by exploring how professionals can use AI rather than be replaced by it. Because AI processes routine tasks quickly and at scale, it lets professionals apply their expertise more broadly, acting as project managers who make strategy-level decisions while the system handles repetitive work~\cite{pym-2021-automation}.
TranslActive gives this role a concrete interface, in which translators set the strategy and the LLM applies it across the text.
Treating professional output as ground truth further strengthens experts’ position, since what the system learns remains anchored to their judgment.
This principle may extend to other creative domains such as writing or visual arts, for which translation, having debated these issues since before LLMs, offers a valuable reference point.

\subsection{Limitations and Future Work}

Participants used TranslActive in a single short session, so we could not examine its integration into professional workflows involving long, multi-chapter texts. TranslActive also used GPT-4o, the latest model at the time of the study; newer models may change both chat-based performance and the quality of extracted intentions. Tasks were limited to Korean–English. Korean is widely used with LLMs, yet LLMs perform worse on it than on high-resource European languages, which makes it a representative rather than best-case setting. TranslActive’s design itself is not tied to any language pair. Because we deliberately placed the chat-based session first to give participants with little LLM experience a common reference, their comparisons may also reflect task familiarity and text differences. A future comparative study could counterbalance both. As participants requested, we plan to release TranslActive and study its use with more translators over longer periods.
\section{Conclusions}

We presented TranslActive, an interactive machine translation system in which translators steer an LLM through intention elements extracted from their requirements and revisions. We designed the system with four translation professors, grounding its rules in translation practice and literature. In a study with 12 translators, participants reported that TranslActive captured their intentions and let them intervene throughout the translation process rather than only post-edit its output. Based on these findings, we discussed directions for interactive machine translation and expert-in-the-loop with AI.

\section*{Acknowledgments}
This work was supported by the National Research Foundation of Korea (NRF) grant funded by the Korean government (MSIT) (No. NRF-2023R1A2C2005209), the Institute of Information \& Communications Technology Planning \& Evaluation (IITP) grant funded by the Korean government (MSIT) [No. RS-2021-II211343, Artificial Intelligence Graduate School Program (Seoul National University)], and by the SNU-Global Excellence Research Center establishment project. The ICT at Seoul National University provided research facilities for this study. We are deeply grateful to the translation professors who generously shared their time and expertise to shape the design of TranslActive, and we thank the translators who participated in our study.

\bibliographystyle{IEEEtran}
\bibliography{ref}
\end{document}